\documentclass[conference,letterpaper]{IEEEtran}
\usepackage[T1]{fontenc}
\usepackage{amsmath,amssymb,amsthm}
\usepackage{booktabs}
\usepackage{tikz}
\usetikzlibrary{arrows.meta}
\usepackage{cite}
\usepackage[hidelinks]{hyperref}

\newtheorem{theorem}{Theorem}
\newtheorem{lemma}{Lemma}
\newtheorem{proposition}{Proposition}

\newcommand{\vn}[1]{\mathsf{#1}}
\newcommand{\Cfull}{\mathcal{C}}
\newcommand{\Cintra}{\mathcal{C}_{\mathrm{intra}}}
\newcommand{\DD}{\mathcal{D}}
\newcommand{\NN}{\mathcal{N}}
\newcommand{\pos}[1]{\left[#1\right]^{+}}
\newcommand{\fl}[3]{\mbox{\(#1|#2\;#3\)}}
\newcommand{\fs}[2]{\mbox{\(#1\;#2\)}}

\definecolor{pieceone}{RGB}{0,82,155}
\definecolor{piecetwo}{RGB}{190,60,20}
\definecolor{mixed}{RGB}{150,85,175}
\definecolor{regionlow}{RGB}{240,243,247}
\definecolor{regionmid}{RGB}{214,221,231}
\definecolor{regionhigh}{RGB}{158,175,198}
\tikzset{
  one/.style={pieceone,line width=0.9pt},
  two/.style={piecetwo,line width=0.9pt,dash pattern=on 3pt off 1.6pt}}

\begin{document}

\title{Inter-Session Coding in Undirected Networks:\\One Unicast, One Multicast}
\author{\IEEEauthorblockN{Xindan Zhang\IEEEauthorrefmark{1}, Sirui Liu\IEEEauthorrefmark{2}\IEEEauthorrefmark{3}, Zongpeng Li\IEEEauthorrefmark{3}\IEEEauthorrefmark{2}, Xiying Fan\IEEEauthorrefmark{4}, Baochun Li\IEEEauthorrefmark{1}}
\IEEEauthorblockA{\IEEEauthorrefmark{1}University of Toronto\quad
\IEEEauthorrefmark{2}Tsinghua University\quad
\IEEEauthorrefmark{3}Quan Cheng Laboratory\quad
\IEEEauthorrefmark{4}University of Science and Technology Beijing\\
Email: xindan.zhang@mail.utoronto.ca, liu-sr24@mails.tsinghua.edu.cn, zongpeng@tsinghua.edu.cn,\\
xiyingfan@ustb.edu.cn, bli@ece.toronto.edu}}
\maketitle

\begin{abstract}
Network coding allows intermediate nodes to combine the information they receive before forwarding it. Intra-session coding combines information only within a single session, whereas inter-session coding allows information from different sessions to be combined so that a single transmission can serve multiple sessions. We show that in undirected networks, inter-session coding can offer a throughput advantage over intra-session coding alone even with just one unicast and one multicast. Our key idea is to merge two of three unicasts into a single multicast and connect the multicast receivers to the original network in a way that preserves the coding advantage. This construction transforms any undirected three-unicast network with a coding advantage into an undirected network with two sessions in which inter-session coding offers a throughput advantage. We use this construction to obtain a 28-vertex network with one unicast and one multicast with three receivers. We prove that the throughput advantage of inter-session coding over intra-session coding alone is \(98/97\). After removing one of the multicast receivers, we show that inter-session coding still offers a throughput advantage of \(162/161\) and characterize the capacity regions with and without inter-session coding. Finally, we prove that for one unicast and one multicast with \(k\) receivers, the throughput advantage of inter-session coding is at most \(2-1/k\).
\end{abstract}

\section{Introduction}
In network coding, intermediate nodes can combine the information they receive and forward the result~\cite{acly}. \emph{Intra-session coding} restricts each such combination to a single session. \emph{Inter-session coding} allows information from different sessions to be combined, so one transmission can serve several sessions.

For intra-session coding in undirected networks, Li et~al.~\cite{lljl,lll} characterized the capacity region by a polynomial-size linear program for allocating edge capacities. The general case with inter-session coding remains open.

In a multiple-unicast network, each source sends an independent message to one destination. The \emph{multiple-unicast conjecture}~\cite{lili,hkl04} stated that in undirected networks, fractional routing achieves every rate vector achievable by network coding. Fractional routing splits messages among paths and forwards the parts without coding.

Since fractional routing is optimal for a single unicast, it is equivalent to intra-session coding for multiple unicasts. Thus the conjecture asserted that inter-session coding offers no throughput advantage. Recent work disproved this conjecture~\cite{zll,bh}, even for three unicasts~\cite{small}.

In a multicast, several receivers demand the same message. Intra-session coding alone can then outperform fractional routing~\cite{ciss}. A comparison with routing therefore cannot isolate the contribution of inter-session coding.

We construct an undirected network in which inter-session coding lets a unicast and a multicast simultaneously approach their individual capacities. With intra-session coding alone, no allocation of edge capacities permits this.

\emph{Results.} For unicast and multicast rates \((R_1,R_2)\), let \(\Cfull\) and \(\Cintra\) denote the capacity regions with and without inter-session coding, respectively. The \emph{throughput advantage} is the least \(\lambda\ge1\) such that \(\Cfull\subseteq\lambda\,\Cintra\). Section~\ref{sec:model} gives the model and proves Theorem~\ref{thm:upper}. We prove Theorem~\ref{thm:reduction} in Section~\ref{sec:reduction} and Theorem~\ref{thm:main} in Sections~\ref{sec:network} and~\ref{sec:intra}.

Our first result converts a coding advantage for three unicasts into a throughput advantage for two sessions.

\begin{figure}[t]
\centering
\begin{tikzpicture}[x=1cm,y=1cm,>={Stealth[length=4.5pt]},font=\footnotesize,
  pt/.style={circle,draw,fill=white,inner sep=0pt,minimum size=12.5pt,font=\scriptsize},
  nw/.style={pt,fill=black!14}]
\draw[black!55,rounded corners=3pt,fill=black!3] (-3.55,-0.05) rectangle (3.55,1.5);
\node[pt] (s1) at (-2.7,0.3) {\(s_1\)};
\node[pt] (t2) at (-0.9,0.3) {\(t_2\)};
\node[pt] (t1) at (0.9,0.3) {\(t_1\)};
\node[pt] (s2) at (2.7,0.3) {\(s_2\)};
\node[pt] (s3) at (-0.9,1.15) {\(s_3\)};
\node[pt] (t3) at (0.9,1.15) {\(t_3\)};
\draw[->,black!60] (s1) to[out=28,in=152] (t1);
\draw[->,black!60] (s2) to[out=152,in=28] (t2);
\draw[->,black!60] (s3)--(t3);
\node[black!70,anchor=west,align=left] at (-3.5,1.15) {network \(\NN\)};
\node[nw] (M) at (0,2.15) {\(\vn{M}\)};
\node[nw] (D2) at (-1.8,-0.95) {\(\vn{D}_{2}\)};
\node[nw] (D12) at (0,-0.95) {\(\vn{D}_{12}\)};
\node[nw] (D1) at (1.8,-0.95) {\(\vn{D}_{1}\)};
\draw[one,->] (M) to[out=180,in=90] (-3.85,1.2) to[out=-90,in=200] (s1);
\draw[two,->] (M) to[out=0,in=90] (3.85,1.2) to[out=-90,in=-20] (s2);
\draw[one,->] (s1)--(D2);\draw[two,->] (t2)--(D2);
\draw[two,->] (t2)--(D12);\draw[one,->] (t1)--(D12);
\draw[one,->] (t1)--(D1);\draw[two,->] (s2)--(D1);
\node[pieceone] at (-1.9,1.83) {\(Y_1\)};
\node[piecetwo] at (1.9,1.83) {\(Y_2\)};
\end{tikzpicture}
\par\medskip
{\footnotesize\setlength{\tabcolsep}{7pt}
\begin{tabular}{@{}lcccc@{}}
New vertex & \(\vn{M}\) & \(\vn{D}_1\) & \(\vn{D}_2\) & \(\vn{D}_{12}\)\\
Neighbors & \(s_1,s_2\) & \(t_1,s_2\) & \(s_1,t_2\) & \(t_1,t_2\)
\end{tabular}\par}
\caption{Construction for Theorem~\ref{thm:reduction}. Of the three original unicasts (gray), \(s_3\to t_3\) remains a unicast. Arrows on new undirected edges show how \(Y_1\) (solid blue) and \(Y_2\) (dashed red) reach the three multicast receivers.}
\label{fig:gadget}
\end{figure}

\begin{theorem}\label{thm:reduction}
Consider three unicasts in an undirected network \(\NN\). For \(j=1,2,3\), let \(s_j\) and \(t_j\ne s_j\) be the source and destination of unicast \(j\). Suppose network coding achieves the rate vector \((r_1,r_2,r_3)\) on \(\NN\). Add a multicast source \(\vn{M}\) and three receivers \(\vn{D}_1,\vn{D}_2,\vn{D}_{12}\), each joined to the two vertices listed in Fig.~\ref{fig:gadget}. Each new edge at \(s_j\) or \(t_j\) has capacity \(r_j\). For the unicast \(s_3\to t_3\) and this multicast, \((r_3,r_1+r_2)\in\Cfull\). This pair belongs to \(\Cintra\) if and only if fractional routing achieves \((r_1,r_2,r_3)\) on \(\NN\).
\end{theorem}

We retain \(s_3\to t_3\) as a unicast. The first two unicast messages \(Y_1\) and \(Y_2\) form a single multicast message \((Y_1,Y_2)\). The new source \(\vn{M}\) sends \(Y_1\) to \(s_1\) and \(Y_2\) to \(s_2\). The original code delivers \(Y_1\) to \(t_1\) and \(Y_2\) to \(t_2\).

Now \(s_1\) and \(t_1\) both hold \(Y_1\), and \(s_2\) and \(t_2\) both hold \(Y_2\). Choosing one vertex from each pair gives four combinations. The pair \((s_1,s_2)\) connects to \(\vn{M}\). Each of the other three pairs delivers both parts to a different multicast receiver.

Applying this construction to the three-unicast counterexample in~\cite{small} gives a network with 28 vertices, 52 edges, and a throughput advantage of \(98/97\) (Proposition~\ref{prop:three}). Removing \(\vn{D}_1\) and its two incident edges still leaves a strict advantage.

\begin{samepage}
\begin{theorem}\label{thm:main}
There is a simple undirected graph with 27 vertices, 50 edges, and integer capacities at most four on which a unicast and a two-receiver multicast from distinct sources have capacity regions
\begin{align*}
\Cfull&=[0,4]\times[0,8],\\
\Cintra&=\{(R_1,R_2)\in\Cfull:\ 17R_1+32R_2\le322\}.
\end{align*}
A finite-length binary linear code achieves a rate pair outside \(\Cintra\).
\end{theorem}
\end{samepage}

We characterize \(\Cfull\) using a binary linear code and cut-set bounds, and \(\Cintra\) using explicit flows and linear programming duality. The throughput advantage is \(162/161\).

\begin{theorem}\label{thm:upper}
For one unicast and one multicast with \(k\) receivers, the throughput advantage is at most \(2-1/k\).
\end{theorem}

For \(k=1\), fractional routing attains the cut-set bound~\cite{hkl} by Hu's theorem~\cite{hu}. For \(k=2\) the bound is \(3/2\).

\emph{Related work.} In an undirected multiple-unicast network, inter-session coding can offer a throughput advantage only if there are at least six distinct terminals~\cite{lqll}. A stronger necessary condition is that the network contain three unicast sessions whose six endpoints are all distinct~\cite{cc}. Theorem~\ref{thm:main} shows that five terminals suffice for a strict throughput advantage when one session is a unicast and the other is a multicast with two receivers.

Liu et~al.~\cite{lhwl,llfc} studied interactions among unicast sessions and introduced session dominance and session decoupling to reduce the verification of the multiple-unicast conjecture to smaller sets of sessions. Since fractional routing is optimal for two unicasts in any undirected network~\cite{hkl,hu}, reducing three unicasts to two unicasts would necessarily eliminate any coding advantage. In Theorem~\ref{thm:reduction}, we merge two of the three unicasts into a single multicast, reducing the number of sessions to two while preserving a strict throughput advantage of inter-session coding over intra-session coding alone.

For a single multicast in an undirected network, Agarwal and Charikar~\cite{ac} showed that the supremum of the coding advantage over fractional routing equals the integrality gap of the bidirected cut relaxation (BCR) for the Steiner tree problem. This gap is at least \(6/5\)~\cite{vicari} and at most \(1.898\)~\cite{pt} (see~\cite{constant,ay,bgt} for earlier bounds). For \(m\) multicast sessions, Braverman and He~\cite{bhmc} showed that network coding can offer an \(\Omega(\log m)\) throughput advantage over fractional routing. Applying the single-multicast upper bound to the edge capacities allocated to each session shows that intra-session coding alone can improve throughput over fractional routing by at most a constant factor. It follows that inter-session coding can offer an \(\Omega(\log m)\) throughput advantage over intra-session coding alone. We study this advantage when there is just one unicast and one multicast.

\section{Inter-Session and Intra-Session Coding}\label{sec:model}
Let \(G=(V,E)\) be an undirected graph with capacities \(c_e\ge0\). The unicast source \(\vn{S}\) holds a message \(X\) of \(B_1\) bits for \(\vn{T}\). The multicast source \(\vn{M}\) holds a message \(Y\) of \(B_2\) bits for every receiver in a set \(\DD\). The messages are independent and uniform, and no other vertex has an input. We assume \(\vn{S}\ne\vn{T}\) and \(\vn{M}\notin\DD\); other terminals may coincide.

A length-\(T\) \emph{network code} fixes the transmission schedule in advance. Each transmission sends one bit over one edge in one direction. The bit may depend on the sender's messages and previously received bits. Edge \(e\) carries at most \(c_eT\) bits in both directions combined. Every receiver must recover its message without error. In an \emph{intra-session code}, each transmission is assigned in advance to one session and may use only that session's message and previously received bits of that session. The capacity regions \(\Cfull\) and \(\Cintra\) are the closures of the sets of rate pairs \((B_1/T,B_2/T)\) achieved by all network codes and by intra-session codes, respectively. The definitions for three unicasts are analogous.

\emph{Fractional routing}, or simply \emph{routing}, splits each unicast message among paths and forwards the parts without coding. A \emph{flow} of value \(R\) from \(s\) to \(t\) assigns a number \(g_{uv}\ge0\) to each arc \((u,v)\), one per edge direction, with net outflow \(R\) at \(s\), \(-R\) at \(t\), and zero elsewhere.

\begin{lemma}[Special case of mFlow~{\cite[Th.~4]{lll}}]\label{lem:lp}
A pair \((R_1,R_2)\) is in \(\Cintra\) if and only if there are a flow \(f\) of value \(R_1\) from \(\vn{S}\) to \(\vn{T}\), numbers \(m_{uv}\ge0\) on the arcs, and for every \(D\in\DD\) a flow \(g^D\) of value \(R_2\) from \(\vn{M}\) to \(D\), such that \(g^D_{uv}\le m_{uv}\) on every arc and
\begin{equation}\label{eq:cap}
f_{uv}+f_{vu}+m_{uv}+m_{vu}\le c_{uv}\quad\text{on every edge }uv.
\end{equation}
\end{lemma}
\begin{proof}
In an intra-session code, let \(Tf'_{uv}\) and \(Tm_{uv}\) be the numbers of bits assigned to the unicast and to the multicast on the arc \((u,v)\). Fix the message of the other session; its bits are then constants. If \(A\subset V\) contains the source of a session but not one of its receivers, then the bits of this session sent from \(A\) to \(V\setminus A\) determine its message. By the max-flow min-cut theorem, the capacities \(f'\) admit a flow \(f\) of value \(B_1/T\), and \(m\) admits a flow of value \(B_2/T\) to each \(D\). The conditions are preserved under limits. Conversely, route \(f\) along paths, and use a linear multicast code~\cite{acly,lyc} on the directed network with capacities \(m\). Its rate can approach \(R_2\).
\end{proof}

The flows \(g^D\) are not added in~\eqref{eq:cap}, because one coded bit can serve all receivers.

\begin{proof}[Proof of Theorem~\ref{thm:upper}]
For \(k=1\), we have two unicasts. The cut-set bound~\cite{hkl} and Hu's theorem~\cite{hu} imply that fractional routing is optimal, so \(\Cfull=\Cintra\).

Now let \(k\) be arbitrary and \((R_1,R_2)\in\Cfull\). For each receiver \(D\), the case \(k=1\) gives a flow \(f^D\) of value \(R_1\) from \(\vn{S}\) to \(\vn{T}\) and a flow \(h^D\) of value \(R_2\) from \(\vn{M}\) to \(D\) that together respect the capacities. Take the averages \(f=\frac1k\sum_Df^D\) and \(m=\frac1k\sum_Dh^D\). They respect the capacities, \(f\) has value \(R_1\), and \(m\) contains the flow \(\frac1kh^D\) of value \(R_2/k\) to every \(D\). By Lemma~\ref{lem:lp}, \((R_1,R_2/k)\in\Cintra\). Also \((0,R_2)\in\Cintra\), because a network code with \(X\) fixed is a code for the multicast alone. Time sharing with weights \(k/(2k-1)\) and \((k-1)/(2k-1)\) gives \(\frac{k}{2k-1}(R_1,R_2)\in\Cintra\).
\end{proof}

\section{From Three Unicasts to Two Sessions}\label{sec:reduction}
For \(J=\{1\},\{2\},\{1,2\}\), receiver \(\vn{D}_J\) in Theorem~\ref{thm:reduction} is adjacent to \(t_j\) for \(j\in J\) and \(s_j\) for \(j\notin J\). If coinciding terminals create two parallel edges, we read them as one edge of capacity \(r_1+r_2\).

\emph{Achievability.} The multicast message is \((Y_1,Y_2)\), where \(Y_j\) has a rate at most \(r_j\) and arbitrarily close to it. The source \(\vn{M}\) sends \(Y_j\) to \(s_j\). The code on \(\NN\) then delivers \(Y_1\) to \(t_1\), \(Y_2\) to \(t_2\), and the unicast message to \(t_3\). Receiver \(\vn{D}_J\) obtains \(Y_j\) from its neighbor \(t_j\) or \(s_j\). Every new edge carries only one \(Y_j\). Hence \((r_3,r_1+r_2)\in\Cfull\). If fractional routing achieves \((r_1,r_2,r_3)\) on \(\NN\), we can use it instead of the code, and \((r_3,r_1+r_2)\in\Cintra\).

\emph{Converse.} Let \((r_3,r_1+r_2)\in\Cintra\). Take \(f\), \(m\), and flows \(g^J\) from \(\vn{M}\) to \(\vn{D}_J\) as in Lemma~\ref{lem:lp}. The edges at \(\vn{M}\) have total capacity \(r_1+r_2\), and so do the edges at every receiver. The multicast therefore fills all new edges, out of \(\vn{M}\) and into the receivers, and \(f\) stays inside \(\NN\). The flow \(g^J\) enters \(\NN\) with value \(r_j\) at \(s_j\) for \(j=1,2\). It leaves \(\NN\) with value \(r_j\) at \(t_j\) if \(j\in J\), and at \(s_j\) if \(j\notin J\).

Let \(A\) be a set of vertices of \(\NN\), and let \(J\) be the set of \(j\in\{1,2\}\) with \(s_j\in A\) and \(t_j\notin A\). If \(J\ne\emptyset\), look at the flow \(g^J\). For \(j\in J\), the value \(r_j\) enters at \(s_j\in A\) and leaves at \(t_j\notin A\). For \(j\notin J\), it enters and leaves at the same vertex \(s_j\) and has no net effect. The net flow of \(g^J\) from \(A\) to its complement in \(\NN\) is thus \(\sum_{j\in J}r_j\), and \(m\) has at least this capacity in that direction. The same holds with \(A\) and its complement exchanged. We add the two bounds. In the edge capacities \(m_{uv}+m_{vu}\), every cut of \(\NN\) has at least the total rate of the pairs \((s_1,t_1)\), \((s_2,t_2)\) that it separates. By Hu's theorem~\cite{hu}, these capacities admit a fractional routing of the two pairs at rates \(r_1,r_2\). In the remaining capacity, \(f\) routes the third pair at rate \(r_3\). \hfill\qedsymbol

\emph{What each receiver does.} Receiver \(\vn{D}_{12}\) alone gives the cut condition for every cut that separates only one of the two pairs, and for every cut with \(s_1,s_2\) on one side and \(t_1,t_2\) on the other. The receivers \(\vn{D}_1\) and \(\vn{D}_2\) are needed only for cuts with \(s_1,t_2\) on one side and \(t_1,s_2\) on the other. Such a cut must carry \(Y_1\) in one direction and \(Y_2\) in the other; \(\vn{D}_1\) accounts for \(Y_1\), and \(\vn{D}_2\) for \(Y_2\). Without one of them the proof fails on these cuts, but a throughput advantage can persist (Section~\ref{sec:network}).

\emph{Lower bound.} Since \(\Cintra\) is closed, Theorem~\ref{thm:reduction} gives a strict throughput advantage whenever fractional routing cannot achieve \((r_1,r_2,r_3)\). We quantify it for equal rates.

\begin{proposition}\label{prop:quant}
Let \(r_1=r_2=r_3=\gamma>0\) in Theorem~\ref{thm:reduction}, and let \(\rho\) be the maximum common rate achievable by fractional routing on \(\NN\). If \((r,2r)\in\Cintra\), then \(r\le\gamma-(\gamma-\rho)/6\). Hence the throughput advantage is at least \(6\gamma/(5\gamma+\rho)\).
\end{proposition}
\begin{proof}
Let \((r,2r)\in\Cintra\) and \(\delta=\gamma-r\ge0\). We can assume \(\gamma>6\delta\); otherwise \(r\le5\gamma/6\) and the claim holds. Take \(f\), \(m\), and \(g^J\) as in Lemma~\ref{lem:lp}, remove all cycles from \(f\) and \(g^J\), and write them as sums of flows on simple paths. At each new vertex the multicast uses at least \(2r\) of the capacity \(2\gamma\), out of \(\vn{M}\) or into the receiver. This leaves at most \(2\delta\) at each new vertex for any other flow.

We delete two kinds of paths. A path of \(f\) through a new vertex uses two of its edges, so the paths of \(f\) through the four new vertices carry at most \(4\delta\) in total. A path of \(g^J\) through one of the two other receivers uses an edge out of that receiver, so these paths carry at most \(2\cdot2\delta=4\delta\) in total. The rest of \(f\) lies in \(\NN\) and has value at least \(r-4\delta=\gamma-5\delta\). The rest of \(g^J\) has value at least \(2r-4\delta=2\gamma-6\delta\). At most \(\gamma\) of it enters \(\NN\) at each \(s_j\), so the shortfalls from \(\gamma\) at \(s_1\) and \(s_2\) sum to at most \(6\delta\). At most \(\gamma\) leaves \(\NN\) at each neighbor of \(\vn{D}_J\).

Let \(A\) and \(J\) be as in the proof of Theorem~\ref{thm:reduction}. Compared with that proof, the net flow of the rest of \(g^J\) from \(A\) to its complement decreases by at most the two shortfalls. It is at least \(\gamma|J|-6\delta\ge(\gamma-6\delta)|J|\), and the same holds with \(A\) and its complement exchanged. As before, Hu's theorem gives a routing of the first two pairs at rate \(\gamma-6\delta\), and \(f\) routes the third pair. Hence \(\gamma-6\delta\le\rho\).
\end{proof}

By Theorem~\ref{thm:upper} with \(k=1\), any two of the three unicasts can be routed at rate \(\gamma\). Averaging over the three choices gives \(\rho\ge2\gamma/3\), so the bound of Proposition~\ref{prop:quant} never exceeds \(18/17\).

\section{A Network With Two Multicast Receivers}\label{sec:network}
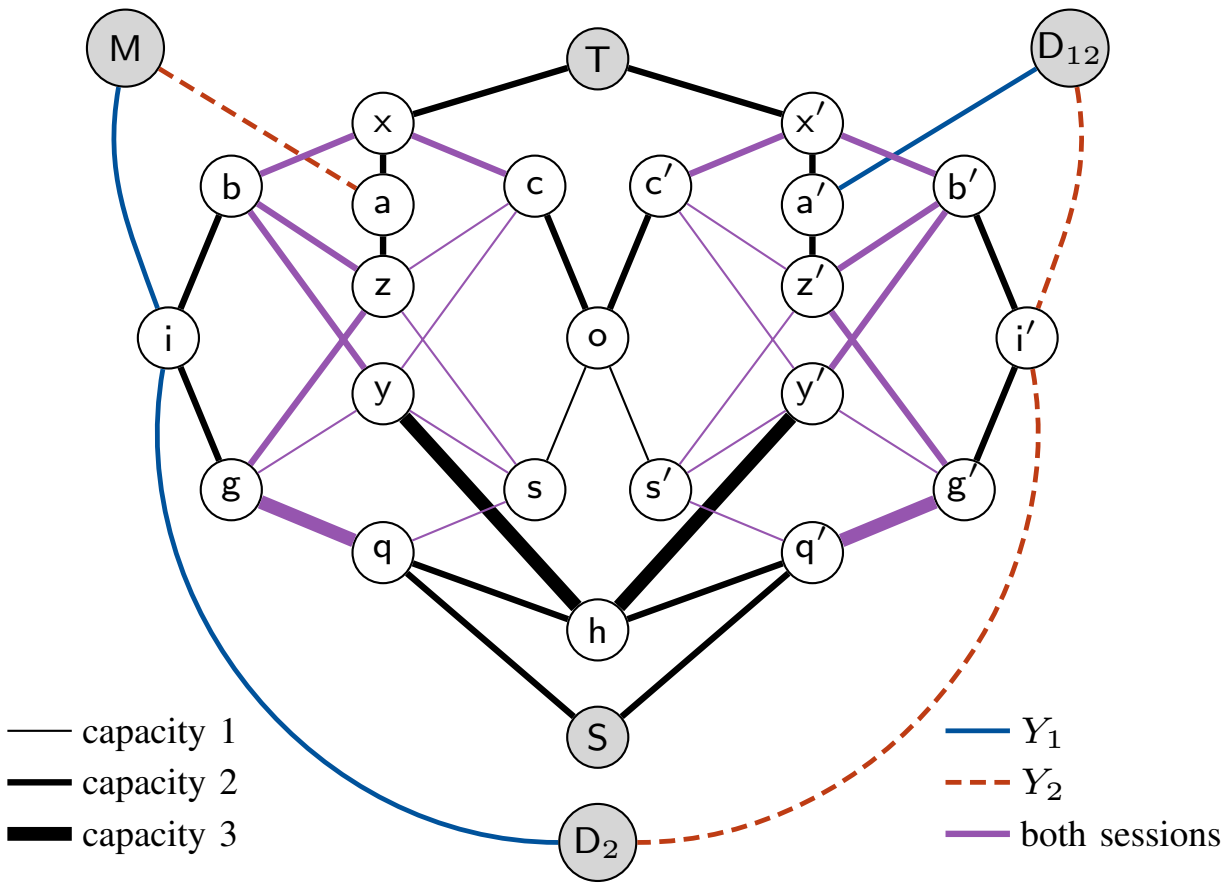
\begin{figure}[t]
\centering
\begin{tikzpicture}[x=1.42cm,y=1.42cm,
  v/.style={circle,draw,fill=white,inner sep=0pt,minimum size=11.5pt,font=\scriptsize},
  tm/.style={v,fill=black!16},nw/.style={v,fill=black!16,minimum size=14.5pt},
  c1/.style={line width=0.4pt},c2/.style={line width=1.2pt},c3/.style={line width=2.6pt},mx/.style={mixed}]
\newcommand{\halfnodes}[3]{%
\node[v] (x#2) at (#1*1,1) {\(\vn{x}\)#3};
\node[v] (b#2) at (#1*1.707,0.707) {\(\vn{b}\)#3};
\node[v] (i#2) at (#1*2,0) {\(\vn{i}\)#3};
\node[v] (g#2) at (#1*1.707,-0.707) {\(\vn{g}\)#3};
\node[v] (q#2) at (#1*1,-1) {\(\vn{q}\)#3};
\node[v] (s#2) at (#1*0.293,-0.707) {\(\vn{s}\)#3};
\node[v] (c#2) at (#1*0.293,0.707) {\(\vn{c}\)#3};
\node[v] (z#2) at (#1*1,0.24) {\(\vn{z}\)#3};
\node[v] (y#2) at (#1*1,-0.26) {\(\vn{y}\)#3};
\node[v] (a#2) at (#1*1,0.62) {\(\vn{a}\)#3};}
\newcommand{\halfedges}[1]{%
\draw[c2] (b#1)--(i#1)--(g#1) (o)--(c#1) (x#1)--(a#1)--(z#1) (q#1)--(h);
\draw[c3] (h)--(y#1);
\draw[c1] (s#1)--(o);
\draw[c2,mx] (x#1)--(b#1) (c#1)--(x#1) (z#1)--(b#1) (z#1)--(g#1) (y#1)--(b#1);
\draw[c3,mx] (g#1)--(q#1);
\draw[c1,mx] (q#1)--(s#1) (z#1)--(s#1) (z#1)--(c#1) (y#1)--(g#1) (y#1)--(s#1) (y#1)--(c#1);
\draw[c2] (S)--(q#1) (T)--(x#1);}
\node[v] (o) at (0,0) {\(\vn{o}\)};
\node[v] (h) at (0,-1.36) {\(\vn{h}\)};
\node[tm] (S) at (0,-1.86) {\(\vn{S}\)};
\node[tm] (T) at (0,1.3) {\(\vn{T}\)};
\halfnodes{-1}{L}{}
\halfnodes{1}{R}{\smash{\('\)}}
\node[nw] (M) at (-2.2,1.35) {\(\vn{M}\)};
\node[nw] (D12) at (2.2,1.35) {\(\vn{D}_{12}\)};
\node[nw] (D2) at (0,-2.35) {\(\vn{D}_{2}\)};
\draw[one] (M) to[out=-100,in=110] (iL);
\draw[two] (M)--(aL);
\draw[two] (D12) to[out=-80,in=70] (iR);
\draw[one] (D12)--(aR);
\draw[one] (iL) to[out=-100,in=180] (D2);
\draw[two] (iR) to[out=-80,in=0] (D2);
\halfedges{L}
\halfedges{R}
\begin{scope}[font=\scriptsize,every node/.style={anchor=mid west,inner sep=2pt,outer sep=0pt,text=black}]
\draw[c1] (-2.75,-1.83)--+(0.3,0) node {capacity 1};
\draw[c2] (-2.75,-2.07)--+(0.3,0) node {capacity 2};
\draw[c3] (-2.75,-2.31)--+(0.3,0) node {capacity 3};
\draw[one] (1.62,-1.83)--+(0.3,0) node {\(Y_1\)};
\draw[two] (1.62,-2.07)--+(0.3,0) node {\(Y_2\)};
\draw[c2,mx] (1.62,-2.31)--+(0.3,0) node {both sessions};
\end{scope}
\end{tikzpicture}
\caption{The 27-vertex network with unicast \(\vn{S}\to\vn{T}\) and multicast \(\vn{M}\to\{\vn{D}_2,\vn{D}_{12}\}\). Black and purple edges form the core. The 24 purple edges carry combinations of both messages. New edges have capacity four. Solid blue edges carry \(Y_1\), dashed red edges \(Y_2\).}
\label{fig:network}
\end{figure}

\emph{The core.} The three-unicast network of~\cite[Sec.~VI]{small} has common rate supremum \(4\) with coding and \(82/21\) with routing. The smaller 15-vertex network of~\cite{small} has eleven unicasts, so Theorem~\ref{thm:reduction} does not apply to it.

A \emph{half} has twelve vertices and twenty edges: the cycle \(\vn{x},\vn{b},\vn{i},\vn{g},\vn{q},\vn{s},\vn{o},\vn{c}\); two vertices \(\vn{z}\) and \(\vn{y}\), each joined to \(\vn{b},\vn{g},\vn{s},\vn{c}\); and the paths \(\vn{x},\vn{a},\vn{z}\) and \(\vn{q},\vn{h},\vn{y}\). The core consists of a half and a primed copy that share \(\vn{o}\) and \(\vn{h}\), a vertex \(\vn{S}\) joined to \(\vn{q},\vn{q}'\), and a vertex \(\vn{T}\) joined to \(\vn{x},\vn{x}'\). It has 24 vertices and 44 edges. In each half \(\vn{qs},\vn{so},\vn{zs},\vn{zc},\vn{yg},\vn{ys},\vn{yc}\) have capacity one, \(\vn{gq}\) and \(\vn{hy}\) have capacity three, and all other edges have capacity two. The unicasts are \(\vn{i}\to\vn{a}'\), \(\vn{a}\to\vn{i}'\), and \(\vn{S}\to\vn{T}\).

\emph{The network.} Apply Theorem~\ref{thm:reduction} to these unicasts in order at rates \((4,4,4)\), omitting \(\vn{D}_1\). Join \(\vn{M}\) to \(\vn{i},\vn{a}\), \(\vn{D}_2\) to \(\vn{i},\vn{i}'\), and \(\vn{D}_{12}\) to \(\vn{a}',\vn{i}'\) by edges of capacity four. The resulting network (Fig.~\ref{fig:network}) has 27 vertices and 50 edges. We chose the receivers by solving the linear program of Lemma~\ref{lem:lp} for each pair.

\begin{lemma}[Core code~\cite{small}]\label{lem:core}
The core has a binary linear code with twelve input streams, four for each unicast. In every round each source feeds one bit into each of its streams, every edge \(e\) carries at most \(c_e\) bits, and every bit sent depends only on bits of earlier rounds. The destination of a stream recovers each bit after a fixed delay of at most 47 rounds.
\end{lemma}

The code is described in~\cite{small}, and Lemma~\ref{lem:core} has also been verified in Lean~4.\footnote{The Lean proofs are available at \url{https://github.com/iqua/li-li-conjecture}. The file \texttt{SixCodeData.lean} lists the 106 streams of the code and the 94 linear relations between them.}

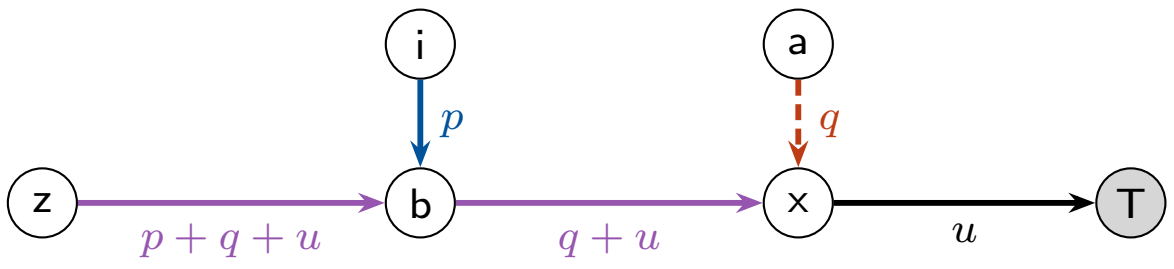
\begin{figure}[t]
\centering
\begin{tikzpicture}[x=1cm,y=1cm,>={Stealth[length=5pt]},font=\footnotesize,
  v/.style={circle,draw,fill=white,inner sep=0pt,minimum size=13pt},tm/.style={v,fill=black!16}]
\node[v] (z) at (0,0) {\(\vn{z}\)};
\node[v] (b) at (2.5,0) {\(\vn{b}\)};
\node[v] (x) at (5,0) {\(\vn{x}\)};
\node[tm] (T) at (7.2,0) {\(\vn{T}\)};
\node[v] (i) at (2.5,1.05) {\(\vn{i}\)};
\node[v] (a) at (5,1.05) {\(\vn{a}\)};
\draw[->,mixed,line width=1.1pt] (z)--node[below]{\(p+q+u\)} (b);
\draw[->,mixed,line width=1.1pt] (b)--node[below]{\(q+u\)} (x);
\draw[->,line width=1.1pt] (x)--node[below]{\(u\)} (T);
\draw[->,one,line width=1.1pt] (i)--node[right]{\(p\)} (b);
\draw[->,two,line width=1.1pt] (a)--node[right]{\(q\)} (x);
\end{tikzpicture}
\caption{One unicast bit \(u\) on its way through the left half. The bit \(p\) is a sum of two bits of \(Y_1\), and \(q\) is a sum of two bits of \(Y_2\). Delays are omitted.}
\label{fig:mix}
\end{figure}

\emph{Where inter-session coding occurs.} Combining \(Y_1\) and \(Y_2\) at \(\vn{o}\) and \(\vn{h}\) requires only intra-session coding. On the 24 purple edges in Fig.~\ref{fig:network}, transmitted bits depend on both messages. In Fig.~\ref{fig:mix}, vertex \(\vn{z}\) sends \(p+q+u\), the sum of two multicast bits and a unicast bit. Vertex \(\vn{b}\) removes \(p\), received from \(\vn{i}\), and \(\vn{x}\) removes \(q\), received from \(\vn{a}\), to recover \(u\).

\begin{proposition}\label{prop:full}
For the 27-vertex network, \(\Cfull=[0,4]\times[0,8]\). For every \(T\ge49\), a binary linear code delivers \(4(T-49)\) unicast bits and \(8(T-49)\) multicast bits in \(T\) rounds.
\end{proposition}
\begin{proof}
All unicast bits leave \(\vn{S}\) through two edges of capacity two, so \(R_1\le4\). A multicast receiver has no input and two edges of capacity four, so \(R_2\le8\).

For the code, number the rounds \(0,\dots,T-1\), split \(Y\) into \(Y_1\) and \(Y_2\), and split each of \(X,Y_1,Y_2\) into four streams. In round \(t\), \(\vn{M}\) sends bit \(t\) of every stream of \(Y_1\) to \(\vn{i}\) and of \(Y_2\) to \(\vn{a}\). The core code runs one round later. Vertices \(\vn{i}\) and \(\vn{a}'\) forward \(Y_1\) to \(\vn{D}_2\) and \(\vn{D}_{12}\), respectively, and \(\vn{i}'\) forwards \(Y_2\) to both. For a stream with delay \(d\), bit \(t\) is forwarded in round \(t+2\) by the source of the stream and in round \(t+d+2\) by its destination. So every new edge carries at most four bits per round. Since \(d\le47\), every stream can carry \(T-49\) message bits, followed by zeros.

As \(T\) grows, the rates tend to \((4,8)\). Replacing message bits by zeros gives all smaller pairs.
\end{proof}

\section{Capacity Region for Intra-Session Coding}\label{sec:intra}
Upper bounds on \(\Cintra\) come from the dual of the linear program in Lemma~\ref{lem:lp}. Write \(\pos{x}=\max\{x,0\}\).

\begin{lemma}\label{lem:dual}
Let \(\varphi_0\) and \(\varphi_D\), \(D\in\DD\), be real functions on \(V\). For an edge \(uv\) put \(\Delta_\ast=\varphi_\ast(u)-\varphi_\ast(v)\) and
\begin{equation}\label{eq:price}
p_{uv}=\max\Bigl\{|\Delta_0|,\ \sum_{D}\pos{\Delta_D},\ \sum_{D}\pos{-\Delta_D}\Bigr\}.
\end{equation}
Then every \((R_1,R_2)\in\Cintra\) satisfies
\[
\bigl(\varphi_0(\vn{S})-\varphi_0(\vn{T})\bigr)R_1+\sum_{D}\bigl(\varphi_D(\vn{M})-\varphi_D(D)\bigr)R_2\le\sum_{e\in E}c_ep_e .
\]
\end{lemma}
\begin{proof}
A flow \(g\) of value \(R\) from \(s\) to \(t\) satisfies \((\varphi(s)-\varphi(t))R=\sum_{(u,v)}g_{uv}(\varphi(u)-\varphi(v))\). Apply this to \(f\) and to each \(g^D\). On an arc \((u,v)\) the flow \(f\) contributes at most \(p_{uv}f_{uv}\), and the flows \(g^D\le m\) together contribute at most \(m_{uv}\sum_D\pos{\Delta_D}\le p_{uv}m_{uv}\). Sum over the arcs and use~\eqref{eq:cap}.
\end{proof}

We call \(\varphi_0,\varphi_D\) \emph{potentials} and \(p_{uv}\) \emph{prices}.

\begin{proposition}\label{prop:intra}
For the 27-vertex network, \(\Cintra\) consists of the pairs in \([0,4]\times[0,8]\) with \(17R_1+32R_2\le322\).
\end{proposition}
\begin{proof}
With the potentials for \(\vn{D}_2,\vn{D}_{12}\) in Table~\ref{tab:pot}, Lemma~\ref{lem:dual} gives \(17R_1+(16+16)R_2\le194+128\). The core contributes \(194\) and the six new edges \(128\) to \(\sum_e c_ep_e\).

Table~\ref{tab:flow} gives flows for \((66/17,8)\) and \((4,127/16)\). Dividing by \(17\) and \(16\), respectively, gives the required flow values. With \(m_{uv}=\max_{D}g^D_{uv}\) on each arc, every edge satisfies~\eqref{eq:cap}. Lemma~\ref{lem:lp} thus gives both corners. The rest follows by convexity and by reducing rates.
\end{proof}

\begin{proof}[Proof of Theorem~\ref{thm:main}]
Propositions~\ref{prop:full} and~\ref{prop:intra} give both regions. At \((4,8)\), \(17R_1+32R_2=324\), so the throughput advantage is \(324/322=162/161\). The code of Proposition~\ref{prop:full} exceeds the bound whenever \(324(T-49)>322T\), i.e., for \(T\ge7939\).
\end{proof}

\section{Other Choices of Receivers}\label{sec:three}
Theorem~\ref{thm:main} uses two of the three receivers in Theorem~\ref{thm:reduction}. We now consider all three, which gives a network with 28 vertices and 52 edges, and then the other two pairs.

\begin{figure}[t]
\centering
\begin{tikzpicture}[x=17.5cm,y=22cm,font=\footnotesize,>={Stealth[length=4.5pt]}]
\def\xo{3.675}\def\yo{7.872}
\begin{scope}[shift={(-\xo,-\yo)}]
\fill[regionlow] (\xo,\yo)--(4,\yo)--(4,7.90476)--(3.714286,8)--(\xo,8)--cycle;
\fill[regionmid] (4,7.90476)--(3.714286,8)--(3.882353,8)--(4,7.9375)--cycle;
\fill[regionhigh] (4,8)--(3.882353,8)--(4,7.9375)--cycle;
\draw[line width=0.8pt] (\xo,8)--(4,8)--(4,\yo);
\draw[line width=0.8pt] (3.882353,8)--(4,7.9375);
\draw[line width=0.8pt,dash pattern=on 3pt off 1.6pt] (3.714286,8)--(4,7.90476);
\foreach \p in {(4,8),(3.882353,8),(4,7.9375),(3.714286,8),(4,7.90476)} \fill \p circle[radius=1.4pt];
\node[above right,inner sep=2pt] at (4,8) {\((4,8)\)};
\node[above,inner sep=3pt] at (3.882353,8) {\((\frac{66}{17},8)\)};
\node[above,inner sep=3pt] at (3.714286,8) {\((\frac{26}{7},8)\)};
\node[right,inner sep=3pt] at (4,7.9375) {\((4,\frac{127}{16})\)};
\node[right,inner sep=3pt] at (4,7.90476) {\((4,\frac{166}{21})\)};
\node at (3.964,7.9885) {\(\Cfull\!\setminus\!\Cintra\)};
\node[rotate=-33.7,below,inner sep=2.5pt] at (3.9412,7.96875) {2 receivers};
\node[rotate=-22.7,below,inner sep=2.5pt] at (3.857,7.95238) {3 receivers};
\node at (3.755,7.905) {\(\Cintra\)};
\draw[->] (\xo,\yo)--(4.045,\yo) node[below] {\(R_1\)};
\draw[->] (\xo,\yo)--(\xo,8.02) node[left] {\(R_2\)};
\foreach \x in {3.7,3.8,3.9,4.0} \draw (\x,\yo)--++(0,-0.002) node[below] {\x};
\foreach \y/\l in {7.9/7.90,7.95/7.95,8.0/8.00} \draw (\xo,\y)--++(-0.003,0) node[left] {\l};
\end{scope}
\end{tikzpicture}
\caption{Capacity regions near \((4,8)\) with truncated axes. In both networks \(\Cfull\) fills the rectangle. \(\Cintra\) lies on or below the solid line for \(\vn{D}_2,\vn{D}_{12}\) (27 vertices) and on or below the dashed line for all three receivers (28 vertices).}
\label{fig:region}
\end{figure}
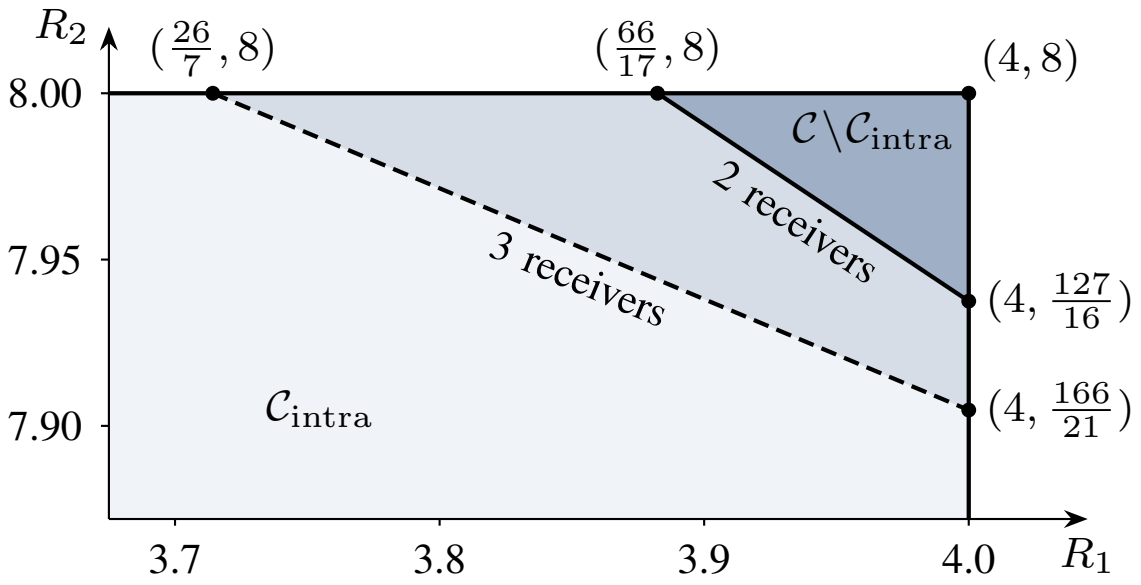

\begin{proposition}\label{prop:three}
(a) With the receivers \(\vn{D}_1,\vn{D}_2,\vn{D}_{12}\) we have \(\Cfull=[0,4]\times[0,8]\), and \(\Cintra\) is the part of \(\Cfull\) with \(7R_1+21R_2\le194\). The throughput advantage is \(98/97\).

(b) With the receivers \(\vn{D}_1,\vn{D}_2\) we have \(\Cintra=\Cfull\).

(c) Raise the capacity of the edge \(\vn{co}\) in the left half from two to three. Network coding still achieves \((4,4,4)\) for the three unicasts on the core and fractional routing does not, but \(\Cintra=\Cfull\) with any two of the three receivers.
\end{proposition}
\begin{proof}
In all cases \(\Cfull=[0,4]\times[0,8]\) by the proof of Proposition~\ref{prop:full}, where \(\vn{a}\) and \(\vn{a}'\) also forward \(Y_2\) and \(Y_1\) to \(\vn{D}_1\). For~(a), apply Lemma~\ref{lem:dual} with the potentials for all three receivers in Table~\ref{tab:pot}. All four drop by \(7\), and the prices, multiplied by the capacities, sum to \(82\) on the core and to \(112\) on the eight new edges. Table~\ref{tab:flowthree} gives flows for the corners \((26/7,8)\) and \((4,166/21)\). For~(b), it gives flows for \((4,8)\).

For~(c), the code of Lemma~\ref{lem:core} still works. The core prices in~(a) are two on \(\vn{Tx},\vn{Tx}'\) and one elsewhere. At these prices the terminals of every unicast have distance \(7\). A routing of common rate \(\rho\) therefore uses capacity of total price at least \(21\rho\). The available total is \(82\) before the change, which gives \(\rho\le82/21\) as in~\cite{small}, and \(83\) after it, so \(\rho\le83/21<4\). Table~\ref{tab:flowthree} gives flows for \((4,8)\) with each pair of receivers.

In each case, divide the path flows in Table~\ref{tab:flowthree} by the indicated scale. The totals are \(R_1\) for the unicast and \(R_2\) for each receiver. As in Proposition~\ref{prop:intra}, setting \(m_{uv}=\max_D g^D_{uv}\) on each arc gives~\eqref{eq:cap} on every edge.
\end{proof}

\begin{table}[!b]
\caption{Potentials \(\varphi_0\) for the Unicast and \(\varphi_J\) for Receiver \(\vn{D}_J\)}
\label{tab:pot}
\centering
\scriptsize
\setlength{\tabcolsep}{2.05pt}
\begin{tabular}{@{}l@{\hspace{3pt}}rrr@{\hspace{7pt}}rrrr@{\hspace{10pt}}l@{\hspace{3pt}}rrr@{\hspace{7pt}}rrrr@{}}
\toprule
 & \multicolumn{3}{c@{\hspace{7pt}}}{\(\vn{D}_2,\vn{D}_{12}\)} & \multicolumn{4}{c@{\hspace{10pt}}}{\(\vn{D}_1,\vn{D}_2,\vn{D}_{12}\)} & & \multicolumn{3}{c@{\hspace{7pt}}}{\(\vn{D}_2,\vn{D}_{12}\)} & \multicolumn{4}{c}{\(\vn{D}_1,\vn{D}_2,\vn{D}_{12}\)}\\
 & \(\varphi_0\) & \(\varphi_{2}\) & \(\varphi_{12}\) & \(\varphi_0\) & \(\varphi_{1}\) & \(\varphi_{2}\) & \(\varphi_{12}\) &
 & \(\varphi_0\) & \(\varphi_{2}\) & \(\varphi_{12}\) & \(\varphi_0\) & \(\varphi_{1}\) & \(\varphi_{2}\) & \(\varphi_{12}\)\\
\midrule
$\vn{S}$ & 17 & 14 & 9 & 7 & 7 & 6 & 4 & $\vn{g}$ & 13 & 14 & 13 & 5 & 7 & 6 & 6\\
$\vn{T}$ & 0 & 16 & 8 & 0 & 6 & 7 & 4 & $\vn{g'}$ & 13 & 14 & 5 & 5 & 7 & 6 & 2\\
$\vn{M}$ & 8 & 16 & 16 & 4 & 7 & 7 & 7 & $\vn{q}$ & 16 & 14 & 10 & 6 & 7 & 6 & 5\\
$\vn{D}_{1}$ & -- & -- & -- & 4 & 0 & 7 & 7 & $\vn{q'}$ & 16 & 14 & 8 & 6 & 7 & 6 & 3\\
$\vn{D}_{2}$ & 0 & 0 & 16 & 4 & 7 & 0 & 7 & $\vn{s}$ & 14 & 16 & 10 & 5 & 6 & 7 & 5\\
$\vn{D}_{12}$ & 8 & 16 & 0 & 4 & 7 & 7 & 0 & $\vn{s'}$ & 14 & 16 & 6 & 5 & 6 & 7 & 3\\
$\vn{a}$ & 8 & 16 & 16 & 3 & 6 & 7 & 7 & $\vn{x}$ & 7 & 16 & 15 & 2 & 6 & 7 & 6\\
$\vn{a'}$ & 8 & 16 & 0 & 3 & 6 & 7 & 1 & $\vn{x'}$ & 7 & 16 & 1 & 2 & 6 & 7 & 2\\
$\vn{i}$ & 10 & 13 & 16 & 4 & 7 & 5 & 7 & $\vn{y}$ & 12 & 14 & 12 & 4 & 7 & 6 & 5\\
$\vn{i'}$ & 10 & 14 & 2 & 4 & 7 & 6 & 1 & $\vn{y'}$ & 12 & 14 & 6 & 4 & 7 & 6 & 3\\
$\vn{b}$ & 9 & 14 & 15 & 3 & 7 & 6 & 6 & $\vn{z}$ & 11 & 16 & 13 & 4 & 6 & 7 & 6\\
$\vn{b'}$ & 9 & 14 & 3 & 3 & 7 & 6 & 2 & $\vn{z'}$ & 11 & 16 & 3 & 4 & 6 & 7 & 2\\
$\vn{c}$ & 10 & 16 & 12 & 3 & 6 & 7 & 5 & $\vn{h}$ & 15 & 14 & 9 & 5 & 7 & 6 & 4\\
$\vn{c'}$ & 10 & 16 & 4 & 3 & 6 & 7 & 3 & $\vn{o}$ & 13 & 16 & 7 & 4 & 6 & 7 & 4\\
\bottomrule
\end{tabular}
\end{table}

\begin{table}[!b]
\caption{Path Flows for \(\vn{D}_2,\vn{D}_{12}\) at \((66/17,8)\) and \((4,127/16)\)}
\label{tab:flow}
\centering
\scriptsize
\begin{tabular}{@{}p{0.985\columnwidth}@{}}
\toprule
\raggedright \emph{Notation for Tables~\ref{tab:flow} and~\ref{tab:flowthree}:} \(18|17\;\vn{azgqhq'g'i'}\) means that this path carries \(18\) at the first corner and \(17\) at the second. Multicast paths omit \(\vn{M}\) at the start and the receiver at the end.\tabularnewline
\raggedright \emph{Scale} \(17|16\): all capacities are multiplied by these numbers.\tabularnewline
\midrule
\raggedright \emph{Unicast} \(\vn{S}\to\vn{T}\), total \(66|64\):
\fl{24}{21}{\vn{Sq'g'z'b'x'T}}, \fl{16}{15}{\vn{SqgzbxT}}, \fl{15}{14}{\vn{SqsycxT}}, \fl{7}{8}{\vn{Sq's'y'c'x'T}}, \fl{1}{1}{\vn{SqgycxT}}, \fl{1}{1}{\vn{Sqhy'b'x'T}}, \fl{1}{1}{\vn{Sq'g'y'c'x'T}}, \fl{1}{1}{\vn{Sq'hycxT}}, \fl{0}{1}{\vn{SqgibxT}}, \fl{0}{1}{\vn{Sq'g'i'b'x'T}}.\tabularnewline
\midrule
\raggedright \emph{Multicast to} \(\vn{D}_2\), total \(136|127\):
\fl{68}{64}{\vn{i}}, \fl{18}{17}{\vn{azgqhq'g'i'}}, \fl{18}{16}{\vn{axbyhy'b'i'}}, \fl{10}{11}{\vn{axcoc'z'b'i'}}, \fl{10}{8}{\vn{azcos'y'g'i'}}, \fl{2}{2}{\vn{axcos'q'g'i'}}, \fl{2}{2}{\vn{axcos'z'g'i'}}, \fl{2}{2}{\vn{azbyhy'b'i'}}, \fl{2}{2}{\vn{azsqhy'b'i'}}, \fl{2}{2}{\vn{azsyhq'g'i'}}, \fl{2}{0}{\vn{axcoc'x'b'i'}}, \fl{0}{1}{\vn{axcoc'z'a'}\vn{D}_{12}\vn{i'}}.\tabularnewline
\midrule
\raggedright \emph{Multicast to} \(\vn{D}_{12}\), total \(136|127\):
\fl{33}{31}{\vn{igqhy'b'i'}}, \fl{25}{25}{\vn{ibyhq'g'i'}}, \fl{17}{16}{\vn{azcoc'x'a'}}, \fl{17}{16}{\vn{azsoc'z'a'}}, \fl{16}{16}{\vn{axcos'z'a'}}, \fl{9}{7}{\vn{axbyhy'c'x'a'}}, \fl{8}{6}{\vn{ibzgyhq's'y'g'i'}}, \fl{7}{9}{\vn{axbzgyhy'g'z'b'x'a'}}, \fl{1}{0}{\vn{axTx'a'}}, \fl{1}{0}{\vn{axcos'z'b'i'}}, \fl{1}{0}{\vn{ibzgyhy'g'i'}}, \fl{1}{0}{\vn{igqSq'g'z'a'}}, \fl{0}{1}{\vn{i}\vn{D}_{2}\vn{i'}}.\tabularnewline
\bottomrule
\end{tabular}
\end{table}

Fig.~\ref{fig:region} shows the regions. By~(b), the receiver \(\vn{D}_{12}\) is necessary in this example. For the remaining pair \(\vn{D}_1,\vn{D}_{12}\), the bound is \(17R_1+36R_2\le354\) and the throughput advantage is \(178/177\). The proof is as for Proposition~\ref{prop:intra}, and we omit the certificate. By~(c), no two of the three receivers suffice in Theorem~\ref{thm:reduction} in general.

\begin{table}[t]
\caption{Path Flows for Proposition~\ref{prop:three}}
\label{tab:flowthree}
\centering
\scriptsize
\begin{tabular}{@{}p{0.985\columnwidth}@{}}
\toprule
\raggedright \emph{All three receivers,} corners \((26/7,8)\) and \((4,166/21)\); scale \(7|42\).\tabularnewline
\midrule
\raggedright \emph{Unicast} \(\vn{S}\to\vn{T}\), total \(26|168\):
\fl{6}{36}{\vn{SqgzbxT}}, \fl{6}{36}{\vn{Sq'g'z'b'x'T}}, \fl{5}{30}{\vn{SqsycxT}}, \fl{5}{30}{\vn{Sq's'y'c'x'T}}, \fl{1}{6}{\vn{SqgycxT}}, \fl{1}{6}{\vn{SqhycxT}}, \fl{1}{6}{\vn{Sq'g'y'c'x'T}}, \fl{1}{6}{\vn{Sq'hy'c'x'T}}, \fl{0}{3}{\vn{SqgibxT}}, \fl{0}{3}{\vn{SqgzaxT}}, \fl{0}{3}{\vn{Sq'g'i'b'x'T}}, \fl{0}{3}{\vn{Sq'g'z'a'x'T}}.\tabularnewline
\midrule
\raggedright \emph{Multicast to} \(\vn{D}_{1}\), total \(56|332\):
\fl{28}{168}{\vn{a}}, \fl{8}{45}{\vn{ibyhy'b'x'a'}}, \fl{8}{45}{\vn{igqhq'g'z'a'}}, \fl{6}{36}{\vn{ibzcoc'x'a'}}, \fl{2}{12}{\vn{igqhq's'z'a'}}, \fl{2}{12}{\vn{igyhy's'z'a'}}, \fl{2}{12}{\vn{igysos'z'a'}}, \fl{0}{2}{\vn{i}\vn{D}_{2}\vn{i'}\vn{D}_{12}\vn{a'}}.\tabularnewline
\midrule
\raggedright \emph{Multicast to} \(\vn{D}_{2}\), total \(56|332\):
\fl{28}{168}{\vn{i}}, \fl{8}{45}{\vn{axbyhq'g'i'}}, \fl{6}{36}{\vn{axcos'z'b'i'}}, \fl{6}{33}{\vn{azgqhy'b'i'}}, \fl{2}{12}{\vn{azbyhq'g'i'}}, \fl{2}{12}{\vn{azcoc'z'b'i'}}, \fl{2}{12}{\vn{azgqhy'g'i'}}, \fl{2}{12}{\vn{azsqhq'g'i'}}, \fl{0}{2}{\vn{a}\vn{D}_{1}\vn{a'}\vn{D}_{12}\vn{i'}}.\tabularnewline
\midrule
\raggedright \emph{Multicast to} \(\vn{D}_{12}\), total \(56|332\):
\fl{14}{81}{\vn{ibyhy'b'i'}}, \fl{13}{78}{\vn{igqhq'g'i'}}, \fl{7}{42}{\vn{axcoc'z'a'}}, \fl{7}{42}{\vn{azcoc'x'a'}}, \fl{7}{39}{\vn{azsos'z'a'}}, \fl{6}{33}{\vn{axbzgyhy'g'z'b'x'a'}}, \fl{0}{4}{\vn{a}\vn{D}_{1}\vn{a'}}, \fl{0}{4}{\vn{i}\vn{D}_{2}\vn{i'}}, \fl{0}{3}{\vn{axbyhy'g'i'}}, \fl{0}{3}{\vn{axbzsos'z'b'x'a'}}, \fl{0}{3}{\vn{igyhy'b'x'a'}}, \fl{1}{0}{\vn{axTx'a'}}, \fl{1}{0}{\vn{igqSq'g'i'}}.\tabularnewline
\midrule
\raggedright \emph{Receivers} \(\vn{D}_1,\vn{D}_2\), rates \((4,8)\), \(\vn{co}\) of capacity two or three; scale \(2\).\\
\(\vn{S}\to\vn{T}\): \fs{2}{\vn{SqgycxT}}, \fs{2}{\vn{SqszcxT}}, \fs{2}{\vn{Sq'g'y'c'x'T}}, \fs{2}{\vn{Sq's'oc'x'T}};\\
\(\vn{M}\to\vn{D}_{1}\): \fs{8}{\vn{a}}, \fs{4}{\vn{ibyhq'g'z'a'}}, \fs{4}{\vn{igqhy'b'x'a'}};\\
\(\vn{M}\to\vn{D}_{2}\): \fs{8}{\vn{i}}, \fs{4}{\vn{axbyhq'g'i'}}, \fs{4}{\vn{azgqhy'b'i'}}.\tabularnewline
\midrule
\raggedright \emph{Receivers} \(\vn{D}_1,\vn{D}_{12}\), rates \((4,8)\), \(\vn{co}\) of capacity three; scale \(1\).\\
\(\vn{S}\to\vn{T}\): \fs{2}{\vn{SqgzbxT}}, \fs{2}{\vn{Sq'g'z'b'x'T}};\\
\(\vn{M}\to\vn{D}_{1}\): \fs{4}{\vn{a}}, \fs{1}{\vn{ibycoc'x'a'}}, \fs{1}{\vn{ibyhq's'z'a'}}, \fs{1}{\vn{igqhy'c'x'a'}}, \fs{1}{\vn{igysoc'z'a'}};\\
\(\vn{M}\to\vn{D}_{12}\): \fs{2}{\vn{axcoc'x'a'}}, \fs{2}{\vn{ibyhy'b'i'}}, \fs{1}{\vn{azcos'z'a'}}, \fs{1}{\vn{azsqhq's'y'c'z'a'}}, \fs{1}{\vn{igqhq'g'i'}}, \fs{1}{\vn{igyhy'g'i'}}.\tabularnewline
\midrule
\raggedright \emph{Receivers} \(\vn{D}_2,\vn{D}_{12}\), rates \((4,8)\), \(\vn{co}\) of capacity three; scale \(2\).\\
\(\vn{S}\to\vn{T}\): \fs{4}{\vn{SqgzbxT}}, \fs{4}{\vn{Sq'g'z'b'x'T}};\\
\(\vn{M}\to\vn{D}_{2}\): \fs{8}{\vn{i}}, \fs{2}{\vn{axcos'y'b'i'}}, \fs{2}{\vn{axcyhq'g'i'}}, \fs{2}{\vn{azcosyhy'g'i'}}, \fs{2}{\vn{azsqhy'b'i'}};\\
\(\vn{M}\to\vn{D}_{12}\): \fs{4}{\vn{axcoc'x'a'}}, \fs{4}{\vn{ibyhy'b'i'}}, \fs{2}{\vn{azcos'z'a'}}, \fs{2}{\vn{azsqhq's'y'c'z'a'}}, \fs{2}{\vn{igqhq'g'i'}}, \fs{2}{\vn{igyhy'g'i'}}.\tabularnewline
\bottomrule
\end{tabular}
\end{table}

\section{Conclusion and Future Directions}\label{sec:conclusion}
We showed that in undirected networks with one unicast and one multicast, inter-session coding can achieve higher throughput than intra-session coding alone. By merging two of three unicasts into a multicast with three receivers, we obtained a network with a throughput advantage of \(98/97\). After removing one receiver, we characterized the capacity regions with and without inter-session coding and found a throughput advantage of \(162/161\).

A linear program characterizes the capacity region for intra-session coding in undirected networks~\cite{lljl,lll}. Even for one unicast and one multicast, we lack a general criterion for deciding from the network topology, edge capacities, and terminal locations whether inter-session coding offers a throughput advantage. A second open problem is to determine the supremum of this advantage for a given number of multicast receivers. For two receivers, our lower bound of \(162/161\) is still far below our upper bound of~\(3/2\).

\section*{Acknowledgment}
We used OpenAI's GPT-6.3 to assist with the theorems and Lean proofs, and Anthropic's Claude Opus~5.6 to review and rewrite the text and figures.
The authors reviewed and verified all AI-assisted content and take full responsibility for the entire paper.


\clearpage
\begin{thebibliography}{10}
\bibitem{acly} R.~Ahlswede, N.~Cai, S.-Y.~R. Li, and R.~W. Yeung, ``\href{https://doi.org/10.1109/18.850663}{Network information flow},'' \emph{IEEE Trans. Inf. Theory}, vol.~46, no.~4, pp.~1204--1216, Jul.~2000.
\bibitem{lljl} Z.~Li, B.~Li, D.~Jiang, and L.~C. Lau, ``\href{https://doi.org/10.1109/INFCOM.2005.1498493}{On achieving optimal throughput with network coding},'' in \emph{Proc. IEEE INFOCOM}, Miami, FL, USA, Mar.~13--17, 2005.
\bibitem{lll} Z.~Li, B.~Li, and L.~C. Lau, ``\href{https://doi.org/10.1109/TIT.2006.874515}{On achieving maximum multicast throughput in undirected networks},'' \emph{IEEE Trans. Inf. Theory}, vol.~52, no.~6, pp.~2467--2485, Jun.~2006.
\bibitem{lili} Z.~Li and B.~Li, ``\href{https://iqua.ece.utoronto.ca/papers/allerton04.pdf}{Network coding: The case of multiple unicast sessions},'' in \emph{Proc. Annu. Allerton Conf. Commun., Control, Comput.}, Monticello, IL, USA, Sep.~29--Oct.~1, 2004.
\bibitem{hkl04} N.~J.~A. Harvey, R.~D. Kleinberg, and A.~Rasala Lehman, ``\href{https://publications.csail.mit.edu/lcs/pubs/pdf/MIT-LCS-TR-964.pdf}{Comparing network coding with multicommodity flow for the \(k\)-pairs communication problem},'' MIT, Cambridge, MA, USA, Tech. Rep. MIT-LCS-TR-964, Nov.~2004.
\bibitem{zll} X.~Zhang, B.~Li, and Z.~Li, ``Network coding can beat routing in undirected multiple-unicast networks,'' \href{https://arxiv.org/abs/2610.09367}{arXiv:2610.09367}, 2026.
\bibitem{bh} M.~Braverman and Z.~He, ``The multiple unicast conjecture is false,'' \href{https://arxiv.org/abs/2610.10108}{arXiv:2610.10108}, 2026.
\bibitem{small} X.~Zhang, B.~Li, and Z.~Li, ``Small counterexamples to the Li--Li conjecture: Fifteen vertices and six terminals,'' \href{https://arxiv.org/abs/2612.32008}{arXiv:2612.32008}, 2026.
\bibitem{ciss} Z.~Li and B.~Li, ``\href{https://iqua.ece.utoronto.ca/papers/ciss04.pdf}{Network coding in undirected networks},'' in \emph{Proc. CISS}, Princeton, NJ, USA, Mar.~17--19, 2004.
\bibitem{hkl} N.~J.~A. Harvey, R.~D. Kleinberg, and A.~Rasala Lehman, ``\href{https://doi.org/10.1109/TIT.2006.874531}{On the capacity of information networks},'' \emph{IEEE Trans. Inf. Theory}, vol.~52, no.~6, pp.~2345--2364, Jun.~2006.
\bibitem{hu} T.~C. Hu, ``\href{https://doi.org/10.1287/opre.11.3.344}{Multi-commodity network flows},'' \emph{Oper. Res.}, vol.~11, no.~3, pp.~344--360, Jun.~1963.
\bibitem{lqll} S.~Liu, L.~Que, Z.~Li, and B.~Li, ``On the multiple-unicast conjecture: Beyond cut metrics,'' \href{https://arxiv.org/abs/2608.06070}{arXiv:2608.06070}, 2026.
\bibitem{cc} X.~Cai and Y.~Chen, ``Routing optimality for demand graphs of matching number at most two,'' \href{https://arxiv.org/abs/2610.17911}{arXiv:2610.17911}, 2026.
\bibitem{lhwl} S.~Liu, Y.~Hou, J.~H. Wang, and Z.~Li, ``\href{https://doi.org/10.1109/INFOCOM59046.2026.11571518}{On the multiple-unicast conjecture: Session dominance},'' in \emph{Proc. IEEE INFOCOM}, Tokyo, Japan, May~18--21, 2026.
\bibitem{llfc} S.~Liu, Z.~Li, X.~Fan, and H.~Chen, ``\href{https://doi.org/10.1109/ISIT62367.2026.11653955}{A session interaction framework for the multiple-unicast conjecture},'' in \emph{Proc. IEEE ISIT}, Guangzhou, China, Jun.~28--Jul.~3, 2026.
\bibitem{ac} A.~Agarwal and M.~Charikar, ``\href{https://doi.org/10.1109/ITW.2004.1405308}{On the advantage of network coding for improving network throughput},'' in \emph{Proc. IEEE ITW}, San Antonio, TX, USA, Oct.~24--29, 2004.
\bibitem{vicari} R.~Vicari, ``Simplex based Steiner tree instances yield large integrality gaps for the bidirected cut relaxation,'' \href{https://arxiv.org/abs/2002.07912}{arXiv:2002.07912}, 2020.
\bibitem{pt} P.~Paschmanns and V.~Traub, ``The bidirected cut relaxation for Steiner tree: Better integrality gap bounds and the limits of moat growing,'' \href{https://arxiv.org/abs/2602.19879}{arXiv:2602.19879}, 2026.
\bibitem{constant} Z.~Li, B.~Li, and L.~C. Lau, ``\href{https://doi.org/10.1109/TIT.2008.2011516}{A constant bound on throughput improvement of multicast network coding in undirected networks},'' \emph{IEEE Trans. Inf. Theory}, vol.~55, no.~3, pp.~1016--1026, Mar.~2009.
\bibitem{ay} A.~Al-Bashabsheh and A.~Yongacoglu, ``\href{https://doi.org/10.1109/ISIT.2007.4557081}{On the capacity bounds of undirected networks},'' in \emph{Proc. IEEE ISIT}, Nice, France, Jun.~24--29, 2007.
\bibitem{bgt} J.~Byrka, F.~Grandoni, and V.~Traub, ``\href{https://doi.org/10.1109/FOCS61266.2024.00052}{The bidirected cut relaxation for Steiner tree has integrality gap smaller than 2},'' in \emph{Proc. IEEE FOCS}, Chicago, IL, USA, Oct.~27--30, 2024.
\bibitem{bhmc} M.~Braverman and Z.~He, ``\href{https://doi.org/10.1109/FOCS63196.2025.00142}{Undirected multicast network coding gaps via locally decodable codes},'' in \emph{Proc. IEEE FOCS}, Sydney, Australia, Dec.~14--17, 2025.
\bibitem{lyc} S.-Y.~R. Li, R.~W. Yeung, and N.~Cai, ``\href{https://doi.org/10.1109/TIT.2002.807285}{Linear network coding},'' \emph{IEEE Trans. Inf. Theory}, vol.~49, no.~2, pp.~371--381, Feb.~2003.
\end{thebibliography}
\end{document}